\documentclass[prd,floatfix,onecolumn,amsmath,amssymb]{revtex4-1}
\usepackage{graphicx,color,dcolumn,booktabs,bm}
\usepackage{subfigure}
\usepackage{amssymb}
\usepackage{longtable}
\usepackage{indentfirst}
\usepackage{epsfig,gensymb,siunitx}
\usepackage{epstopdf}   
\usepackage{slashed}  
\usepackage{cases}
\usepackage[pdfpages]{xcolor}
\definecolor{maroon}{RGB}{139,25,150}
\usepackage{multirow}
\usepackage{float}
\usepackage{pgf}
\usepackage{physics}
\usepackage[colorlinks, citecolor=blue,anchorcolor=red,menucolor=red, linkcolor=red,filecolor=red,runcolor=red,urlcolor=blue,frenchlinks=red, urlcolor=blue]{hyperref}

\usepackage{tikz}
\usetikzlibrary{decorations.pathmorphing}

\begin{document}

	\preprint{}
	
\title{\color{maroon}{Comprehensive Study of Charmed-Meson Fragmentation Functions at FCC-ee and FCC-hh}}

	\author{Muhammad Goharipour$^{1}$}
\email{mugohari@cern.ch}
\email{mgoharipour@dogus.edu.tr}
\thanks{Corresponding author}

\author{K.~Azizi$^{1}$}
\email{kazizi@dogus.edu.tr}

\affiliation{
$^{1}$Department of Physics, Faculty of Engineering and Natural Sciences, Dogus University, Dudullu-\"{U}mraniye, 34775 Istanbul, T\"urkiye}

\date{\today}

\begin{abstract}

We present a comprehensive phenomenological study of inclusive charmed-meson production ($D^{*+} + D^{*-}$, $D^0 + \bar{D}^0$, and $D^+ + D^-$) under the kinematic conditions of the Future Circular Collider (FCC). The main goal is to study the impact of different fragmentation function (FF) determinations on theoretical predictions for both its electron-positron (FCC-ee) and hadron-hadron (FCC-hh) collision programs. We first investigate the differences between the individual FF sets, including KKKS08, AKSRV17, SKM18, and SMSKT19 and their scale dependence through time-like QCD evolution. Then, we calculate the single-inclusive annihilation (SIA) spectra at FCC-ee for center-of-mass energies of $ \sqrt{s}=91.2,\ 160,\ 240,$ and $ 365 $ GeV, as well as the double-differential cross sections of inclusive charmed-meson production in proton-proton collisions at $ \sqrt{s}=100 $ TeV and central rapidity over the transverse-momentum range $ 20\leq p_T\leq500 $ GeV. Our results indicate sizeable and strongly momentum-fraction-dependent differences among the FF predictions in SIA. For FCC-hh, we find that the choice of FFs can lead to differences of up to approximately $ 40\% $ in the predicted cross sections, whereas the differences arising from the choice of modern parton distribution functions do not exceed approximately $ 7\% $. A detailed uncertainty analysis for $ D^{*\pm} $ production shows that the residual perturbative scale uncertainties are considerably larger than the propagated PDF uncertainties. However, they can be significantly smaller than the spread among the central FF predictions, particularly at large transverse momenta. Furthermore, we show that a substantial cancellation of the residual scale dependence is occurred in ratios of predictions obtained using different PDF sets.
Our results demonstrate the complementary potential of future FCC-ee and FCC-hh measurements to constrain heavy-quark and gluon to charmed-meson FFs, and provide a powerful framework more to test of their universality.

\end{abstract}

\maketitle

\section{Introduction}\label{sec:one} 

Within the framework of perturbative Quantum Chromodynamics (QCD), the theoretical description of identified-hadron production in high-energy scattering processes is given by universal, nonperturbative objects known as fragmentation functions (FFs)~\cite{Albino:2008gy,Metz:2016swz,Xing:2026bfe,Borsa:2026lfp}. In the collinear factorization framework of QCD~\cite{Collins:1989gx,Collins:1985ue}, parton-to-hadron FFs, $ D_i^H(z,\mu_{FF})$, describe the transition from a parton $ i $ to a hadron $ H $ carrying a fraction $ z $ of its momentum at fragmentation scale $ \mu_{FF}$. Therefore, they provide an essential connection between perturbatively calculable partonic cross sections and experimentally measurable hadronic observables, and hence, testing the limits of color confinement, and exploring the complex dynamics of hadronization. Due to their nonperturbative nature, FFs cannot be determined directly from fixed-order perturbative QCD calculations. As a consequence, they must be rigorously extracted through comprehensive global analyses of experimental data just like as nonperturbative parton distrubution functions (PDFs)~\cite{Accardi:2016ndt,Gao:2017yyd,Ethier:2020way}, $ f_i(x,\mu_F) $, which encode the probability density of finding a parton $i$ carrying a fraction $x$ of the longitudinal momentum of the parent hadron at factorization scale $ \mu_F $. To this aim, the available measurements of single-inclusive hadron production in electron-positron ($ e^+e^- $) annihilation (SIA), semi-inclusive deep-inelastic scattering (SIDIS), and proton-proton ($ pp $) collisions are usually used to put constraints on the fragmentation of quarks and gluons into identified hadrons. SIA, $ e^+e^-\to H+X $, provides a clean setting for extracting FFs because the initial state carries no hadronic structure,  In processes involving protons, the same FFs enter convolutions with PDFs and partonic hard-scattering cross sections. Therefore, a joint study of these processes can test the universality of FFs and identify which aspects of hadron production are most sensitive to fragmentation, proton structure, or the perturbative calculation.

Over the past few decades, considerable theoretical and phenomenological efforts have been devoted to the determination of FFs for light charged hadrons, especially pions, kaons, and protons at both next-to-leading order (NLO) and next-to-next-to-leading order (NNLO), by several independent groups~\cite{Kretzer:2000yf,Kniehl:2000fe,Bourhis:2000gs,Albino:2005me,Albino:2008fy,deFlorian:2007aj,Hirai:2007cx,dEnterria:2013sgr,deFlorian:2014xna,deFlorian:2017lwf,Bertone:2017tyb,Bertone:2018ecm,Soleymaninia:2018uiv,Sato:2019yez,Moffat:2021dji,Borsa:2021ran,Soleymaninia:2020bsq,Abdolmaleki:2021yjf,Khalek:2021gxf,Borsa:2023zxk,Gao:2024dbv,Gao:2024nkz,Gao:2025hlm,Gao:2025bko,Li:2024etc,Zhou:2024cyk,Soleymaninia:2025cvi,Soleymaninia:2026xjq,Soleymaninia:2026edd}. These analyses differ in the choice of data sets included, the functional forms adopted at the initial scale, the treatment of heavy-quark thresholds and higher-order perturbative QCD corrections considered, and the methodology used to propagate experimental and theoretical uncertainties.
More recent developments have further emphasized the inclusion of diverse scattering processes, the role of charge asymmetries in isolating non-singlet combinations, the sensitivity to gluon fragmentation, the consistency of the extracted FFs with isospin and charge-conjugation symmetries, the importance of reliable uncertainty quantification, and the investigation of theoretical effects associated with hadron-mass corrections, small-momentum-fraction dynamics, and perturbative scale dependence. These efforts have provided precision phenomenology at present and future high-energy colliders where one can finds out better the interplay between perturbative parton dynamics and nonperturbative hadronization.

Despite these advances in the light-flavor sector, achieving a similarly high-precision, data-driven understanding of heavy-flavor fragmentation has been always a crucial challenge. This is because precise knowledge of these FFs is essential for interpreting heavy-flavour measurements at present and future colliders, for testing the universality of hadronization, and for constraining PDFs in hadronic collisions~\cite{Mele:1990cw,Braaten:1994bz,Cacciari:1998it,Cacciari:2005uk,Kniehl:2011bk,Gladilin:2014tba,Helenius:2018uul,Dadfar:2021jsk,Corcella:2022zna,Bonino:2023icn,Biello:2024zti,Cacciari:2024kaa,Celiberto:2024omj,Altmann:2024kwx,Barattini:2025wbo}. Note that thanks to the substantial mass of the heavy quarks compared with $\Lambda_{\rm QCD}$, their production can be computed perturbatively, while the subsequent hadronization into hadrons is a nonperturbative process governed by FFs.
Compared with the light-hadron sector, relatively few phenomenological analyses have been devoted to the determination of charm- and bottom-meson FFs in recent years~\cite{Kneesch:2007ey,Anderle:2017cgl,Soleymaninia:2017xhc,Salajegheh:2019srg,Salajegheh:2019nea,Epele:2026dia,Salajegheh:2019ach,Czakon:2022pyz}. Moreover, there are significant discrepancies among the available FF sets, which can in turn lead to substantial differences in theoretical predictions for heavy-flavor hadron production, particularly at the energies accessible at future colliders. These discrepancies may originate from several sources, including the choice of experimental datasets, the treatment of heavy-quark mass effects, the choice of functional forms used to parametrize the FFs, and the perturbative accuracy of the theoretical calculations. Note also that the kinematic coverage and experimental precision of currently available heavy-flavor production measurements remain considerably more limited than those for light-hadron production. This restricts the extent to which heavy-flavor FFs can be reliably constrained. In this context, the proposed Future Circular Collider (FCC), including both $ e^+e^- $ (FCC-ee)~\cite{FCC:2018evy} and $ pp $ (FCC-hh)~\cite{FCC:2018vvp} collision programs, offers promising opportunities to improve our understanding of heavy-flavor fragmentation.

Measurements of open-charm production span a wide range of energies and initial states. In $e^+e^-$ annihilation, experiments at the $B$-factories (CLEO~\cite{CLEO:2004enr}, Belle~\cite{Belle:2005mtx,Belle:2024vua}) near the $\Upsilon(4S)$ resonance and at LEP (DELPHI~\cite{DELPHI:1993gqe}, ALEPH~\cite{ALEPH:1999syy}, OPAL~\cite{OPAL:1994cct,OPAL:1997edj}) on the $Z$ pole have provided high-precision spectra of $D^0$, $D^+$ and $D^{*+}$ mesons. Note that the low-energy and $Z$-pole measurements probe different electroweak flavour weights and provide an excellent touchstone for testing the scale evolution of FFs. However, despite significant progress in theoretical calculations, residual tensions between low-energy ($B$-factory) and high-energy (LEP) data persist and highlight the need for additional precise measurements~\cite{Cacciari:2005uk,Gaggero:2022hmv,Ghira:2023bxr,Bonino:2023icn,Ghira:2024nkk,Cacciari:2024kaa}. In $pp$ collisions, charm production has been measured extensively at Tevatron~\cite{CDF:2003vmf,CDF:2016lht} and LHC~\cite{LHCb:2015swx,LHCb:2016ikn,ALICE:2012mhc,ALICE:2012inj,ALICE:2017olh,ALICE:2019nxm,ALICE:2021mgk,ALICE:2023sgl,CMS:2021lab,ATLAS:2011chi,ATLAS:2015igt,ATLAS:2024vne,Zhu:2026vab} 
at various center-of-mass energies spanning $\sqrt{s} = 1.96\text{ TeV}$ to $13\text{ TeV}$. Note that these measurements include both prompt and inclusive productions. The distinction between them matters when comparing these measurements with theory, since the inclusive sample also contains charmed mesons from weak decays of bottom hadrons. Despite these experimental advancements, significant variations persist among different global FF determinations.

The future experimental program at the FCC offers two complementary settings for studying these differences~\cite{Proceedings:2017ocd,deBlas:2025gyz,dEnterria:2025hbe,dEnterria:2025pml}. The FCC-ee, running at $\sqrt{s} = 91.2\text{ GeV}$ (Z-pole) up to $365\text{ GeV}$ ($t\bar{t}$ threshold), provides testing timelike evolution over a wide range of scales and an ideal, clean environment to constrain charm FFs across a broad range of $z$. Flavour tagging and separate measurements of prompt and bottom-decay contributions would help distinguish charm fragmentation from the softer component associated with bottom hadrons. At FCC-hh, differential charm-meson spectra at multi-TeV centre-of-mass energies (e.g. $\sqrt{s} = 100\text{ TeV}$) would test the same FFs in a gluon-sensitive environment, particularly at extreme kinematic regimes, where gluon saturation and small-$x$ PDF uncertainties become dominant factors. The sensitivity achievable at FCC-hh will depend on how well fragmentation and perturbative uncertainties can be controlled. In this way, a systematic phenomenological investigation of charm-meson production under FCC conditions is essential for assessing the reliability of existing FF sets and identifying their dominant sources of uncertainty. 

In this work, we perform a comprehensive phenomenological study of charm meson production ($ D^{*\pm} $, $D^0+\bar D^0$, and $D^\pm$) under FCC-ee and FCC-hh kinematic conditions. To this aim, we reconstruct several FF sets from their published parametrizations and evolve them with timelike DGLAP evolution. 
For FCC-ee, we compare SIA differential cross sections at $ \sqrt{s}=91.2,\ 160,\ 240, $ and $ 365 $ GeV using these FF sets to evaluate their discrepancies and demonstrate the potential of future FCC-ee measurements to refine heavy-flavor FF constraints.
For FCC-hh, we use a modified version of the \texttt{INCNLO} package~\cite{Aversa:1988vb,Aurenche:1999nz} to compute $ d^2\sigma/(dp_T\,dy)$ at NLO in the zero-mass approximation at rapidity $ y=0 $ and transverse momentum $ 20\leq p_T\leq500 $ GeV. The $ D^{*\pm} $ comparison uses KKKS08~\cite{Kneesch:2007ey}, AKSRV17~\cite{Anderle:2017cgl}, and SKM18~\cite{Soleymaninia:2017xhc} FF sets, while the $D^0+\bar D^0$ and $D^\pm$ comparisons use KKKS08 and SMSKT19~\cite{Salajegheh:2019nea}. The hadroproduction predictions retain the fitted bottom contribution. We also quantify the dependence on different modern PDF sets and their associated uncertainties and examine the residual scale uncertainties arising from higher-order QCD corrections.

\section{Charm Meson FFs}\label{sec:two}

As mentioned in the Introduction, in collinear factorization, the theoretical description of inclusive production of an identified charmed meson $ H $ in SIA, SIDIS, and hadronic collisions relies fundamentally on universal FFs $D_i^H(z,\mu_{FF})$ which give the probability density that a parton $i$ produces a hadron $H$ carrying a longitudinal momentum fraction $z$ of the parent parton at fragmentation scale $\mu_{FF}$. These nonperturbative inputs are determined through the global analysis of the relevant experimental data at an initial scale and evolved to $ \mu_{FF} $ using the time-like Dokshitzer-Gribov-Lipatov-Altarelli-Parisi (DGLAP) evolution equations~\cite{Gribov:1972ri,Altarelli:1977zs,Dokshitzer:1977sg}. In the present study, to evaluate the sensitivity of future measurements of SIA at FCC-ee and hadroproduction at FCC-hh to heavy-flavor fragmentation dynamics, we examine several specialized FF sets available in the literature for $D^0$, $D^+$, and $D^{*+}$ mesons.  Since the two processes weight the partonic channels differently, a comparison of the FFs helps identify which differences between FF sets can affect each observable.

Several phenomenological analyses have extracted FFs for charmed mesons.
The KKKS08 analysis~\cite{Kneesch:2007ey} determined NLO FFs for all three mesons in both the zero-mass (ZM) and general-mass (GM) variable-flavour-number schemes by fitting the combined Belle, CLEO, ALEPH and OPAL SIA data, and examined the numerical impact of finite-mass corrections. 
For the FF comparisons presented here and the SIA cross-section comparisons in the following section, we use the KKKS08 ``GM global fit''. In contrast, for the $pp$ cross section comparisons in Sec. III, we employ their ``ZM global fit'' to ensure consistency with the treatment of hard scattering in our NLO ZM hadroproduction calculation.
The AKSRV17 analysis~\cite{Anderle:2017cgl} determined $ D^{*\pm} $ FFs at NLO through a global analysis of ALEPH and OPAL SIA data, inclusive hadroproduction measurements, and ATLAS measurements of $ D^{*\pm} $ production inside jets. Since the hadronic measurements provide additional sensitivity to gluon fragmentation, their FFs are particularly relevant to the FCC-hh studies.
SKM18~\cite{Soleymaninia:2017xhc} determined $ D^{*\pm} $ FFs at both NLO and NNLO from ALEPH and OPAL SIA measurements at the $ Z $ pole. However, their fit used only a zero-mass scheme and was restricted to the LEP data. 
SMSKT19~\cite{Salajegheh:2019nea} performed analogous NLO and NNLO analyses for $D^0$ and $D^+$ considering OPAL measurements at the $ Z $ pole and using inclusive and bottom-tagged spectra. Although they treated the partonic coefficient functions in the zero-mass scheme, they included the meson mass in the SIA kinematics.
More recently, the Heavy Meson (Hymn) collaboration has reported progress toward a determination that separates prompt, non-prompt, and inclusive charm-meson production and examines the effect of including LHC data~\cite{Epele:2026dia}. However, public grids are not yet available. 
These studies differ significantly in their data selection, treatment of heavy-quark masses, perturbative order, FF parametrizations, and constraints on the gluon fragmentation channel. Consequently, their predictions need not agree even when evaluated at the same scale. In this section we first compare these FF sets at several fragmentation scales. In the following sections, we investigate how their differences propagate to observable cross sections for meson production in SIA and  $ pp $ collisions at FCC.

\begin{figure}[!tb]
    \centering
\includegraphics[scale=0.85]{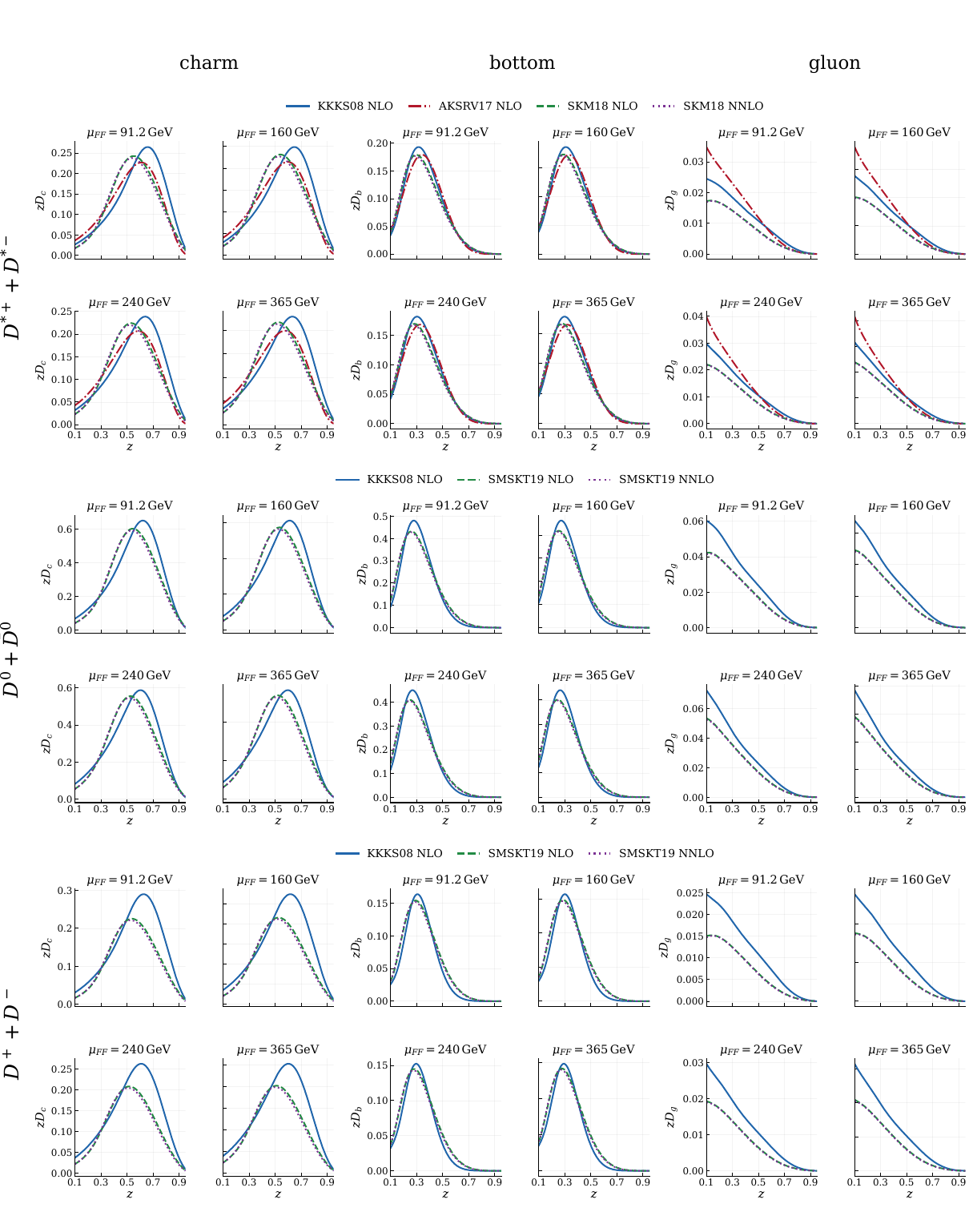}   
\caption{Central parton-to-charmed-meson fragmentation functions $ zD_i^H(z,\mu_{FF}) $ at $ \mu_{FF}=91.2, 160, 240 $ and $ 365 $ GeV. The rows show $ D^{*\pm} $, $ D^0+\bar D^0 $, and $ D^++D^-$. The columns show charm, bottom, and gluon fragmentation. KKKS08 denotes the NLO GM global fit. The legend identifies the perturbative order of each set. All curves use the charge-summed convention. }
\label{fig:FFs_Comparison}
\end{figure}

Figure~\ref{fig:FFs_Comparison} compares $ zD_i^H(z,\mu_{FF}) $ as a function of $z$ for charm (left panels), bottom (middle panels) and gluon (right panels) fragmenting into the charge sum $D^{*+} + D^{*-}$ (top row), $D^0+\bar D^0$ (middle row), and $D^+ + D^-$ (bottom) at four fragmentation scale $ \mu_{FF}=91.2, 160, 240 $ and $ 365 $ GeV. The results are obtained using
KKKS08 (NLO, GM global fit), AKSRV17 (NLO), SKM18 (NLO and NNLO), and SMSKT19 (NLO and NNLO) FF sets. 
Note that to generate these results, the published central parametrizations were implemented and independently evolved using the \texttt{APFEL++} package through the time-like DGLAP evolution equations~\cite{Bertone:2015cwa,Bertone:2017gds}. Unlike modern PDF analyses and recent light-hadron FF extractions, which commonly provide Hessian eigenvector sets or Monte Carlo replicas for uncertainty estimation, the original FF analyses considered here do not provide the information required for a consistent uncertainty propagation across all three meson species. Consequently, FF uncertainties cannot be propagated into the cross-section predictions presented in the following sections. Instead, we use the spread among the central predictions of the different FF sets as an indicative measure of the theoretical uncertainty associated with the choice of FFs. 

The comparison probes both the normalization and the $ z $ dependence of the FFs. Several features can be deduced. The charm-quark FFs generally peak at relatively large values of $z$ and exhibit only modest changes in shape as the fragmentation scale increases, Nevertheless, considerable differences in both shape and magnitude are observed among the various FF sets, particularly in the intermediate-$z$ region. These differences remain approximately stable under scale evolution. In contrast, the bottom-quark FFs tend to peak at smaller values of $z$ than their charm-quark counterparts and the various FF sets show reasonably good agreement around the peak region. The gluon FF shows the most pronounced differences in shape. In particular, AKSRV17 exhibits a substantially larger gluon contribution at small $z$, reflecting its nonzero parametrized gluon input. The gluon FFs in the other sets are generated entirely through perturbative QCD evolution. These differences also reflect the still limited direct experimental constraints on the gluon fragmentation into charmed mesons.
Overall, increasing the fragmentation scale softens the heavy-quark distributions and increases the small-$ z $ gluon contribution. Moreover, there is no any remarkable difference between the NLO and NNLO results.

It is worth noting that differences among the gluon FFs can have a different impact in SIA and in $ pp $ collisions because the associated partonic weights differ. Consequently, the observed differences among the FF sets are expected to propagate into the SIA and hadronic production cross sections examined in the following sections.  In particular, the spread among the gluon FFs may have a more pronounced impact on charmed-meson production in $pp$ collisions at FCC-hh energies, where gluon-initiated channels dominate at moderate transverse momenta.  The present comparison thus provides an estimate of the theoretical uncertainty associated with the choice of charmed-meson FF parametrizations, rather than a statistically defined uncertainty. It also underscores the potential of future high-precision, high-statistics FCC measurements to improve constraints on these FFs and reduce the corresponding uncertainties in theoretical predictions.

\section{Charm-meson production in SIA at FCC-ee}\label{sec:three} 

In this section, we investigate the impact of different FF determinations introduced in the previous section on the production of charmed mesons in SIA under the kinematic conditions relevant to the FCC-ee physics program. In particular, we consider the processes $ e^+e^-\rightarrow H+X $, where $ H=D^{*+}+D^{*-}$, $D^0+\bar D^0$, and $D^++D^-$, at four center-of-mass energies, $\sqrt{s}=91.2, 160, 240,$ and $365$ GeV to cover the full energy span of the planned FCC-ee, correspond to the $ Z $-pole and higher energies up to the top-quark pair production threshold. Actually, the main objective is to quantify how differences among the available charmed-meson FF sets propagate into physical observables. The stability of the resulting predictions under perturbative QCD corrections can also be examined. Note that although the differences between FF determinations considered in this study are clearly visible at the level of the individual FFs, their impact on SIA cross section is not necessarily straightforward, since it involves convolutions of the FFs with perturbatively calculable partonic coefficient functions. Therefore, a comparison at the cross-section level is essential for evaluating the phenomenological consequences of the differences observed in Fig.~\ref{fig:FFs_Comparison}.

According to the collinear QCD factorization theorem~\cite{Collins:1989gx,Collins:1985ue}, the inclusive differential cross section for producing a charmed meson $ H $ can be expressed as
\begin{equation}
\frac{d\sigma^H}{dx}= \sum_{i=q,\bar q,g}
\int_x^1\frac{dz}{z}\, \frac{d\hat{\sigma}_i}{d\hat{x}} \left(\hat{x}=\frac{x}{z},\mu_R,\mu_{FF}\right) D_i^H(z,\mu_{FF})\,,
\label{eq:Eq1}
\end{equation}
where $ d\hat{\sigma}_i/d\hat{x} $ represents the partonic hard-scattering cross section for producing parton $i$ at renormalization scale $\mu_R$ and factorization scale $\mu_{FF}$, $ x=2E_H/\sqrt{s} $ denotes the scaled hadron energy in the massless kinematic approximation, and $D_i^H(z,\mu_{FF})$ is the universal non-perturbative FF of parton $i$ into hadron $H$. The sum runs over the active quark, antiquark, and gluon fragmentation channels.

To ensure a consistent comparison across the various FF sets, all SIA differential cross sections are computed within a unified theoretical framework using the \texttt{APFEL++} package~\cite{Bertone:2017gds}. The procedure is as follows: starting from the published central FF parametrizations at their respective initial scales, the distributions are evolved to $\mu_R = \mu_{FF} = \sqrt{s}$ via the time-like DGLAP evolution equations and convoluted with the complete massless SIA coefficient functions at the corresponding perturbative order. Both photon and $Z$-boson exchange, as well as their interference are included and the calculation is performed in the five-flavour neutral-current channel. 
Note also that the inclusive contributions from the weak decays of bottom hadrons that are already encoded in the $b\to D$ FFs are retained, so that the predictions correspond to inclusive charmed-meson production rather than exclusively prompt production. In order to make a meaningful comparison among the different FF sets, we evaluate the cross sections at NLO. For SKM18 and SMSKT19, we additionally present the corresponding NNLO predictions using NNLO FF inputs, time-like splitting functions, and SIA coefficient functions, together with three-loop running of the strong coupling constant $\alpha_s$. In this way, the comparison allows us to distinguish the differences associated with the choice of FF parametrization from those arising when the perturbative accuracy is increased.
Moreover, to highlight the relative differences in both normalization and spectral shape, we focus directly on the ratios of the central absolute cross-section predictions relative to the KKKS08 NLO (GM global fit) baseline over the scaled energy range $0.1 \leq x \leq 0.95$.

\subsection{$D^{*\pm}$ production}

\begin{figure}[!tb]
    \centering
\includegraphics[scale=0.6]{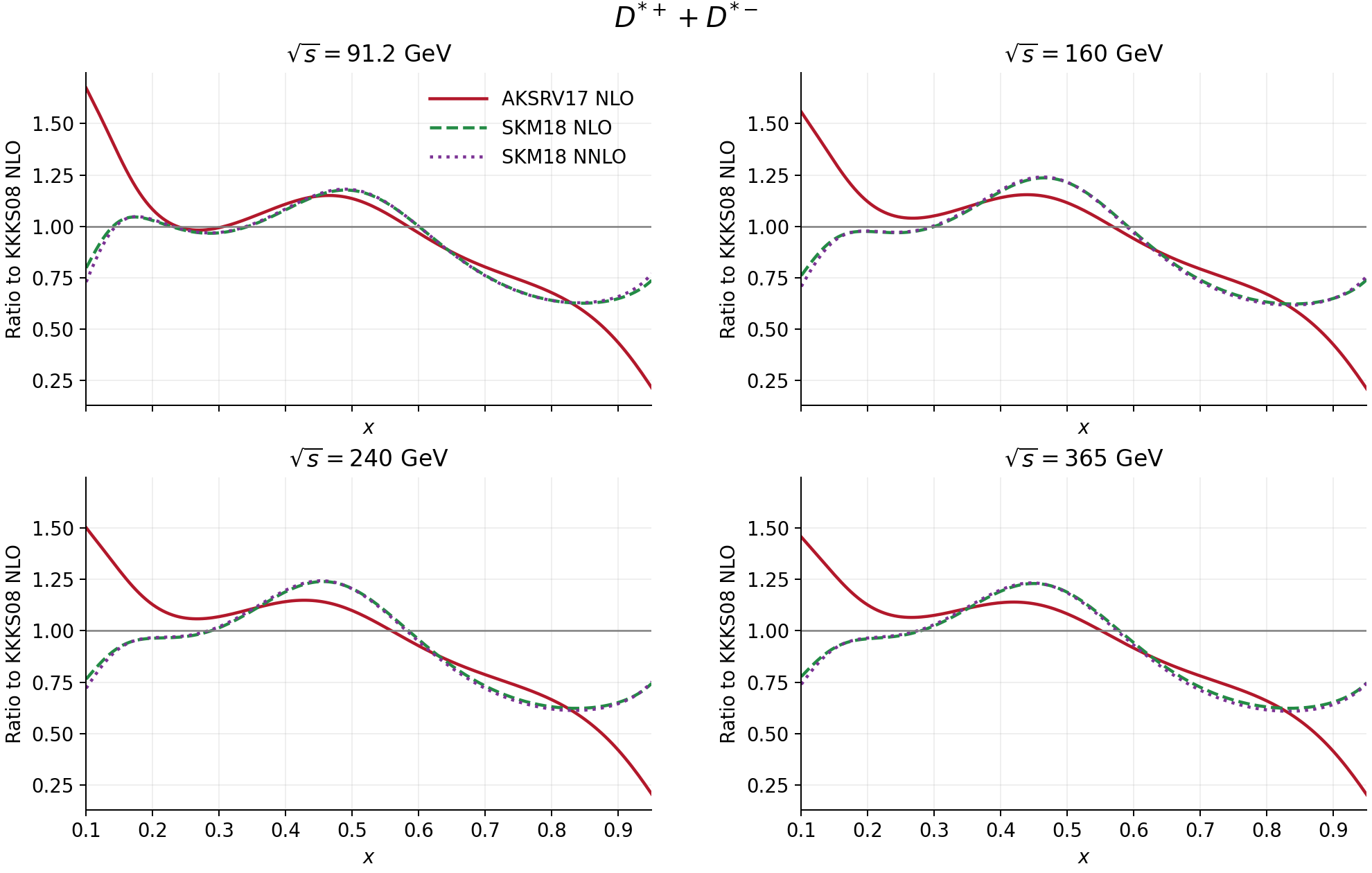}   
\caption{Ratios of the central predictions for the inclusive differential cross section  of $ D^{*+}+D^{*-} $ production in SIA, calculated using AKSRV17 NLO, SKM18 NLO, and SKM18 NNLO, to the KKKS08 NLO reference prediction at $ \sqrt{s}=91.2,\ 160,\ 240, $ and 365 GeV.  }
\label{fig:Dstar_SIA}
\end{figure}
We first consider the inclusive production of charged vector charm mesons, $ D^{*+}+D^{*-} $. Figure~\ref{fig:Dstar_SIA} displays the ratios of the AKSRV17 NLO, SKM18 NLO, and SKM18 NNLO predictions to the KKKS08 NLO reference as functions of $ x $ at the four FCC-ee energies $\sqrt{s}=91.2$, 160, 240 and 365 GeV. A striking feature of these results is the considerable difference between AKSRV17 and the other FF determinations, particularly in the small- and large-$ x $ regions.
Overall, one can separate the whole spectrum into three regions in $ x $. At small-$x$ region ($x \lesssim 0.25$), the AKSRV17 prediction lies systematically above KKKS08 so that the excess reaches $\sim50$--$60\%$ at the $Z$ pole and remaining of comparable size at higher energies. This behavior directly reflects the substantially larger, nonzero parametrized gluon FF in AKSRV17 at small $z$ (see Fig.~\ref{fig:FFs_Comparison}). In contrast, SKM18 (both NLO and NNLO) starts below the reference at the lowest $x$ values (around $0.75$--$0.80$ at $x = 0.1$) and rapidly approach unity once $x\gtrsim0.2$. In the intermediate region $0.3\lesssim x\lesssim0.6$ all three FF sets exhibit a characteristic bump relative to KKKS08, peaking around $x \approx 0.45$, with deviations typically at the $10$--$20\%$ level. This excess can be attributed to the differences in the shape and magnitude of the charm-quark FFs in the intermediate-$z$ regime, coupled with the transition from pure $Z$-pole couplings at $91.2\text{ GeV}$ to mixed $\gamma^*/Z$ electroweak flavour weights at higher energies. At large-$x$ region ($x \gtrsim 0.6$), all predictions drop significantly below the KKKS08 baseline. A steeper drop of AKSRV17 prediction compared with the SKM18 prediction reflects the softer high-$z$ tail of its charm-to-$D^*$ FF.

Overall, the SKM18 predictions show a much closer agreement with KKKS08 over a substantial part of the $ x $ range. Note that the observed cross-section differences among these FF sets cannot be attributed exclusively to gluon fragmentation, since the inclusive SIA spectrum receives contributions from several partonic channels with different electroweak and perturbative weights. Therefore, the discrepancies  indicate the combined effects of the different quark and gluon FFs.
Moreover, despite the changes in center-of-mass energy, the overall structure of the ratios remains remarkably stable. This suggests that the differences among the central FF parametrizations are not eliminated by time-like QCD evolution over the energy range considered.
Another point should be mentioned is regarding to the perturbative stability of the SKM18 predictions. The NLO and NNLO curves are nearly indistinguishable over most of the displayed $ x $ interval, with only small deviations at the lowest values of $ x $ and in the large-$ x $ region. This indicates that, for the kinematic conditions considered here, moving from NLO to NNLO produces relatively modest changes in the predicted cross-section ratios. Consequently the differences between the central predictions obtained from different FF determinations should receive more attention.

\subsection{$D^0+\bar D^0$ production}

\begin{figure}[!tb]
    \centering
\includegraphics[scale=0.6]{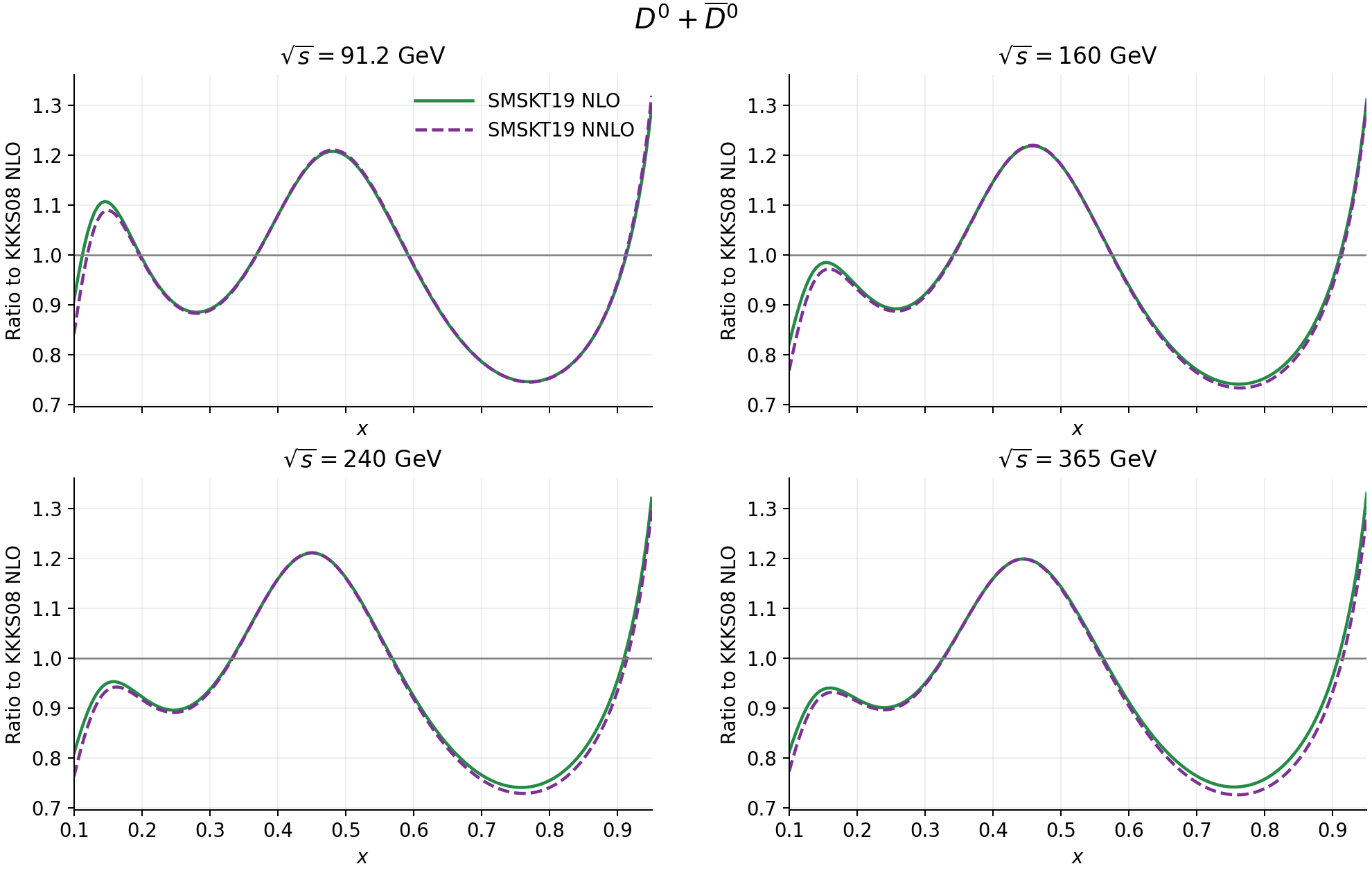}   
\caption{Ratios of the central predictions for the inclusive differential cross section  of $D^0 + \bar{D}^0$ production obtained with SMSKT19 at NLO and NNLO, normalized to the KKKS08 NLO prediction, at $ \sqrt{s}=91.2,\ 160,\ 240, $ and 365 GeV.  }
\label{fig:D0_SIA}
\end{figure}

We next examine the inclusive production of neutral charmed mesons. 
Figure~\ref{fig:D0_SIA} shows the analogous central prediction ratios for $D^0 + \bar{D}^0$ production, comparing the SMSKT19 NLO and SMSKT19 NNLO sets against the KKKS08 NLO baseline. As can be seen, at the $Z$ pole, the SMSKT19 predictions exhibit a nontrivial dependence on the scaled energy $ x $. To be more precise, there is an alternating pattern of enhancement and suppression which demonstrates that the differences between SMSKT19 and KKKS08 are not described by a simple overall normalization factor. Instead, the two FF determinations predict different shapes for the inclusive $ D^0+\bar D^0 $ spectrum so that SMSKT19 gives a larger cross section in the intermediate-$ x $ region around the broad maximum, whereas KKKS08 predicts a larger cross section around the high-$ x $ minimum of the ratio.
Overall, the amplitude of these oscillations is of order $20$--$25\%$.

At higher center-of-mass energies, the overall structure remains similar, although some changes are observed in the low-$x$ region. Actually, as the centre-of-mass energy increases the intermediate-$x$ peak and high-$ x $ minimum remain prominent while the low-$x$ structure becomes progressively flatter. The relatively weak dependence of the ratios on $ \sqrt{s} $ indicates that the differences between these two FF sets persist after evolution to the higher FCC-ee energies. This observation is consistent with the comparison of the corresponding FFs in Fig.~\ref{fig:FFs_Comparison}, where significant differences among the FFs of various sets were found even at large fragmentation scales.
The NLO and NNLO SMSKT19 curves stay very close to each other at all four energies, though at higher energies, small differences become visible, particularly towards the lower and upper ends of the interval. 
These findings indicate that the higher-order corrections to the coefficient functions and evolution kernels largely cancel in the ratio to the NLO reference. Therefore, the small separation between the two curves should not be interpreted as an isolated estimate of the NNLO hard-scattering correction.

\subsection{$D^\pm$ production}

\begin{figure}[!tb]
    \centering
\includegraphics[scale=0.6]{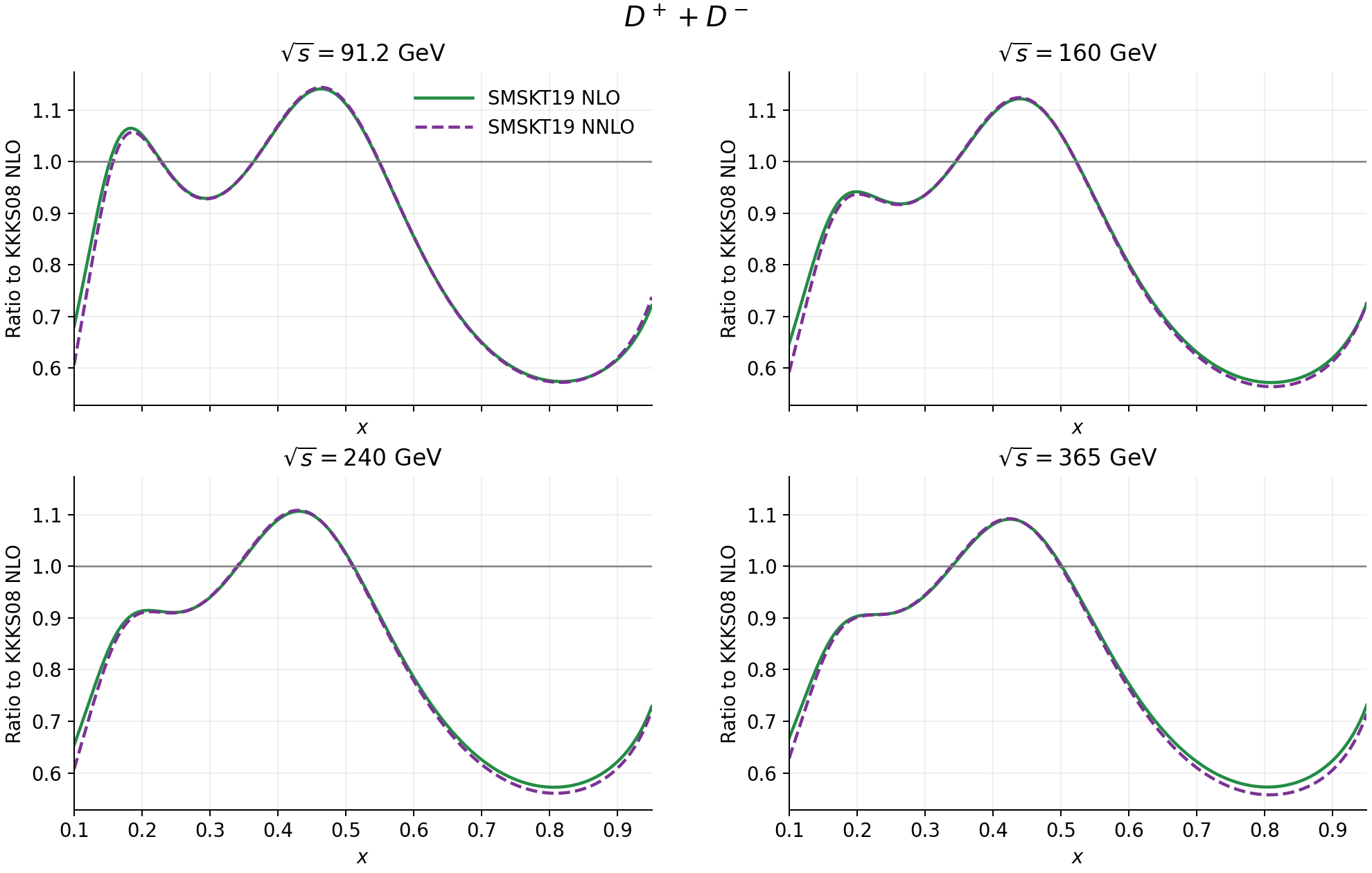}   
\caption{Same as Fig.~\ref{fig:D0_SIA}, but for inclusive $ D^++D^- $ production. }
\label{fig:Dplus_SIA}
\end{figure}

Figure~\ref{fig:Dplus_SIA} shows the corresponding results for inclusive charged pseudoscalar charm-meson production, $ D^++D^- $. As in the $D^0 + \bar{D}^0$ case, we compare the SMSKT19 NLO and NNLO predictions with the KKKS08 NLO reference. The most important feature is the relatively large suppression of the SMSKT19 predictions at both small and large $ x $ (up to $ 40\% $), together with a moderate enhancement at intermediate $ x $.
As the center-of-mass energy increases, the qualitative behaviour is preserved with only some changes in the low-$x$ region and little shifts towards smaller $x$ of the broad maximum which is consistent with the softening of the FFs under time-like QCD evolution. Again the difference between the NLO and NNLO SMSKT19 results is minor. Some separation appears at small $x$ and near the high-$x$ minimum, especially at the higher center-of-mass energies.

A comparison of the neutral and charged pseudoscalar channels reveals an enhancement around intermediate $x$ and a suppression around $ x\simeq0.75$--$0.8$ in the SMSKT19 predictions of both $D^0 + \bar{D}^0$ and $ D^++D^- $ productions. However, the magnitude of these effects differs substantially. Another important difference appears at the upper end of the $x$ interval where the $D^0 + \bar{D}^0$ ratios rise above unity, whereas the $ D^++D^- $ ratios remain below unity throughout the corresponding high-$x$ region. This demonstrates that the differences between the two FF determinations are strongly dependent on the identified meson species so that the agreement or disagreement between two FF sets for one charmed-meson channel cannot necessarily be generalized to another.

\subsection{Implications for FCC-ee phenomenology}

The comparisons presented in this section exhibit several common features that are relevant for future precision studies of charmed-meson production at the FCC-ee. Most importantly, the discrepancies between the predictions of different global FF sets are significant even when the calculations are performed at a common perturbative order. These differences, reaching $20\%$--$40\%$ across the bulk of the kinematic range and exceeding $50\%$ near the kinematic boundaries, are strongly dependent on the scaled energy $x$ and cannot generally be represented by a constant normalization shift. 
The most pronounced discrepancies appear at low $x$, where gluon fragmentation is enhanced, and at the highest $x$, where the detailed shape of the heavy-quark FFs dominates. It is also important to emphasize that the observed differences should be interpreted as an indication of the sensitivity of the predicted spectra to the choice of FF parametrization, rather than as a rigorous estimate of the total theoretical uncertainty. Nevertheless, the results demonstrate that nonperturbative FF parametrization choices, data selection, and heavy-quark mass treatments currently dominate the theoretical uncertainty in SIA charm production.

As a second consequence, we realize that the relative differences among the central predictions exhibit only a moderate dependence on the center-of-mass energy from the $Z$ pole to the $t\bar t$ threshold. This indicates that QCD evolution alone does not remove the differences associated with the original FF parametrizations and their fitted experimental constraints. Therefore,
high-precision measurements at several FCC-ee energies would provide complementary constraints on both the input parametrisations and their scale dependence. Moreover, across all three charmed-meson species and all four center-of-mass energies, a striking feature of Figs.~\ref{fig:Dstar_SIA}--\ref{fig:Dplus_SIA} is the close agreement between the NLO and NNLO predictions within the SKM18 and SMSKT19 families. Actually, the inclusion of NNLO corrections induces only minor shifts (typically within $1$--$3\%$) at the small- and  large-$x$ boundaries.

Finally, the results obtained highlight the importance of considering different charmed-meson species separately. To be more precise, the significant differences between the \(D^0+\bar D^0\) and \(D^++D^-\) ratios, as well as the distinct behaviour observed for \(D^{*\pm}\), indicate that the available FF determinations do not lead to a universal pattern of deviations across all charm-meson channels. Therefore, complementary constraints on the charm, bottom, and gluon FFs can be obtained by  performing precise measurements of identified $D$-meson spectra, particularly when supplemented by flavour-tagged information and a separation of prompt and bottom-decay contributions.
Overall, the sizeable and meson-dependent differences observed among the central predictions provide strong motivation for improved global analyses incorporating high-precision data from future electron-positron facilities.
Such measurements have the potential to discriminate among the present FF sets and hence reduce their uncertainties that currently limit theoretical predictions for open-charm production. In the following section, we extend our investigation to charmed-meson production in $ pp $ collisions at the FCC-hh, where the different partonic production mechanisms offer a complementary test of the same nonperturbative FF inputs.

%

\section{Charmed-Meson Hadroproduction at FCC-hh}\label{sec:four}

Having investigated the impact of different charmed-meson FF determinations on the SIA cross sections at FCC-ee, in this section, we extend our phenomenological investigation to single-inclusive charmed-meson production in $ pp $ collisions, $pp \to H + X$, under the kinematic conditions of FCC-hh at a center-of-mass energy of $\sqrt{s} = 100\text{ TeV}$. In contrast to SIA, hadroproduction at multi-TeV energies involve an interplay between the PDFs of the incoming protons, the perturbatively calculable partonic hard-scattering cross sections, and the FFs describing the transition of the outgoing partons into the observed hadron and also provide complementary sensitivity to gluon fragmentation. This makes FCC-hh an essential testing ground for probing the universality of FFs. Moreover, a simultaneous investigation of charmed-meson production at FCC-ee and FCC-hh is particularly interesting for assessing the phenomenological consequences of the differences among the FF sets observed in Sec.~\ref{sec:two}.

\subsection{Theoretical setup and FF comparison}

Within the framework of collinear factorization~\cite{Collins:1989gx,Collins:1985ue}, the differential cross section for process $pp \to H + X$ in $ pp $ collisions can be expressed as
\begin{equation}
\frac{d^2\sigma^{pp \to H X}}{dp_T\,dy} = \sum_{a,b,c} \int dx_a\,dx_b\,dz\,
f_a^p(x_a,\mu_F) f_b^p(x_b,\mu_F) \,  d\hat{\sigma}_{ab \to c X}(x_a, x_b, z,  p_T, y, \mu_R, \mu_F, \mu_{FF}) \otimes D_c^H(z, \mu_{FF})\,,
\label{eq:Eq2}
\end{equation}
where $p_T$ and $y$ denote the transverse momentum and rapidity of the produced charm meson. The PDFs of the incoming protons are denoted by $ f_a^p(x_a,\mu_F) $ and \(f_b^p(x_b,\mu_F)\), with $ x_a $ and $x_b $ being the corresponding longitudinal momentum fractions, while the fragmentation of the outgoing parton $ c $ into the observed charmed meson $ H $ is denoted by  $ D_c^H(z,\mu_{FF}) $. Here, $ d\hat{\sigma}_{ab \to c X} $ contains the perturbatively calculable partonic hard-scattering cross sections and the appropriate kinematic factors, and $ \mu_R $, $ \mu_F $, and $ \mu_{FF} $ represent the renormalization, factorization and fragmentation scales, respectively.  The sum runs over all contributing partonic channels. Therefore, precise knowledge of both FFs and PDFs, as well as their evolution governed by the DGLAP equations, is crucial for minimizing theoretical uncertainties in high-energy processes.

In the present study, we compute the double-differential cross section of Eq.~(\ref{eq:Eq2}) for inclusive $ D^{*+}+D^{*-} $,  $ D^0+\bar D^0 $, and $ D^++D^- $ production at NLO accuracy using a modified version of the \texttt{INCNLO} package~\cite{Aversa:1988vb,Aurenche:1999nz}. The calculations are performed within the ZM-VFNS which is expected to be increasingly reliable in the kinematic region where the transverse momentum of the produced charmed mesons is considerably larger than the relevant heavy-quark masses. To this aim, all calculations are performed at central rapidity $y = 0$ over the transverse momentum range $20 \leq p_T \leq 500\text{ GeV}$. The centre-of-mass energy is fixed to the nominal FCC-hh value $\sqrt{s}=100$ TeV.  For the central theoretical predictions presented below, the renormalization, factorization, and fragmentation scales are chosen to be equal to the transverse momentum of the observed charmed meson, namely, $ \mu_R=\mu_F=\mu_{FF}=p_T $. Note that as in the SIA calculations presented in the previous section, inclusive contributions originating  from bottom fragmentation into charmed mesons are retained as parametrized within the respective FF sets.  Consequently, the theoretical predictions presented here correspond to inclusive rather than exclusively prompt charmed-meson production.

To investigate the dependence of the theoretical predictions on the choice of charmed-meson FFs, we employ the KKKS08, AKSRV17, and SKM18 NLO FF sets for $ D^{*+}+D^{*-} $ production, and the KKKS08 and SMSKT19 NLO FF sets for $ D^0+\bar D^0 $ and $ D^++D^- $ production. However, to maintain consistency with the ZM treatment of the partonic hard-scattering cross sections, here we employ ZM global fit parametrizations of KKKS08 set. Moreover, since the present hadroproduction calculations are performed at NLO accuracy, we consider only the NLO versions of the SKM18 and SMSKT19 FF sets. The other theoretical inputs, like PDFs that are taken from NNPDF4.0 NLO analysis~\cite{NNPDF:2021njg}, are kept fixed in the FF comparisons so that the observed differences can be associated with the choice of FF determination. We investigate the sensitivity to PDFs as well as the scale uncertainties later.

\begin{figure}[!tb]
    \centering
\includegraphics[scale=0.95]{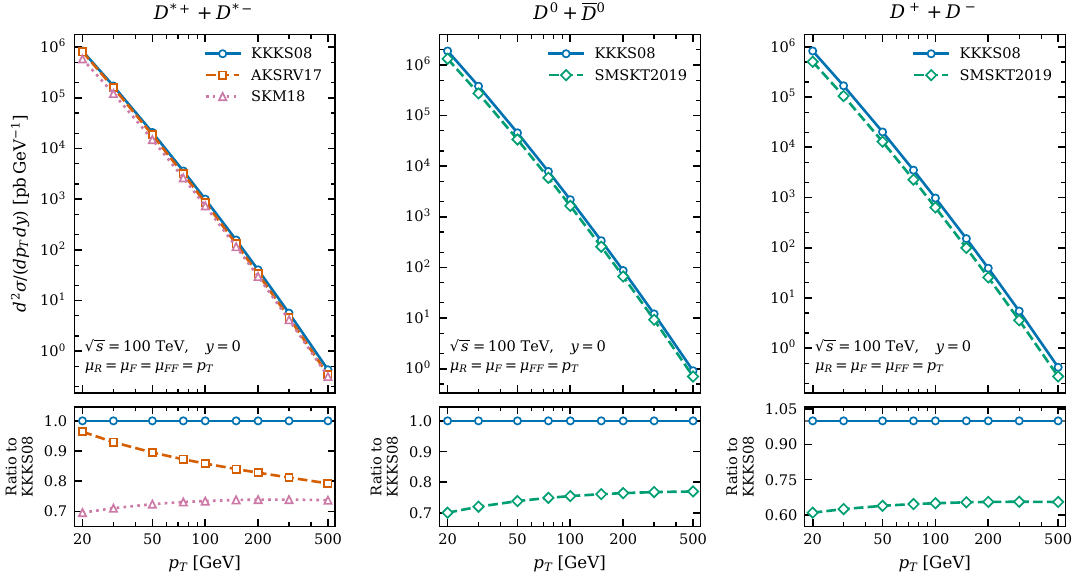}   
\caption{NLO double-differential cross sections $d^2\sigma/(dp_T\,dy)$ (upper panels) and ratios to the KKKS08 baseline (lower panels) for $D^{*+} + D^{*-}$ (left), $D^0 + \bar{D}^0$ (middle), and $D^+ + D^-$ (right) production in $pp$ collisions at $\sqrt{s} = 100\text{ TeV}$ and $y = 0$, evaluated with $\mu_R = \mu_F=\mu_{FF}= p_T$. }
\label{fig:FCC100_all_mesons}
\end{figure}

Figure~\ref{fig:FCC100_all_mesons} shows the NLO theoretical predictions obtained for the double-differential cross sections of $ D^{*+}+D^{*-} $ (left panels), $ D^0+\bar D^0 $  (middle panels), and $ D^++D^- $ (right panels) production.  In the upper panels, we present the absolute differential cross sections obtained using the various FF sets, while the corresponding ratios with respect to the KKKS08 NLO predictions are displayed in the lower panels. As can be seen from the upper panels, 
across all three meson channels, the differential cross sections decrease steeply  with increasing \(p_T\) over approximately six orders of magnitude. 
This is expected from the underlying partonic matrix elements and the decreasing parton luminosities at large momentum fractions. Although the predictions obtained using different FF sets exhibit a broadly similar transverse-momentum dependence, considerable differences in both normalization and $p_T$ slope can be observed, especially from the lower panels. Overall, KKKS08 systematically yields larger cross sections than the other FF sets for all three meson species over the entire investigated $ p_T $ range.

Several other key features can be observed across the transverse momentum spectrum. Considering the results obtained for $ D^{*+}+D^{*-} $ production,
one finds that the AKSRV17 predictions are relatively close to those obtained using KKKS08 at the lower end of the transverse-momentum range ($ 4\% $ smaller at $ p_T=20 $ GeV). However, the difference between them increases gradually with increasing $ p_T $ (up to $ 20\% $ at $ p_T=500 $ GeV). In contrast, the SKM18 predictions is approximately $ 25-30\% $ smaller than the KKKS08 prediction and the difference between them decreases slightly with increasing $ p_T $. On the other hand, the difference between the AKSRV17 and SKM18 predictions becomes considerably smaller as the transverse momentum increases. Although they lead to significantly different cross sections at relatively small  $ p_T $,  their predictions approach each other at larger $ p_T $ values.
Considering the comparison of individual partonic FFs presented in Sec.~\ref{sec:two}, this behavior reflects the interplay between AKSRV17's substantially larger small-$z$ gluon FF, which enhances production at moderate $p_T$ where gluon-gluon scattering dominates, and its softer large-$z$ charm FF, which suppresses the high-$p_T$ tail where valence-like quark fragmentation becomes increasingly important. Note also that unlike SKM18, which was determined exclusively from SIA measurements, AKSRV17 also included hadroproduction and hadron-in-jet measurements in its global analysis which provide additional sensitivity to gluon fragmentation.
Nevertheless, the observed transverse-momentum dependence of the ratios cannot be attributed exclusively to the differences among the gluon FFs. To be more precise, the observed differences reflect the combined effects of the magnitude, shape, and scale dependence of the individual partonic FFs, together with the changing weights of the contributing hard-scattering channels.

For $ D^0+\bar D^0 $ and $ D^++D^-$ production, the SMSKT19 predictions are systematically smaller than corresponding ones obtained using KKKS08. At the lower end of the $p_T$ range, their discrepancy is approximately $ 30\% $ and $ 40\% $ for neutral and charged pseudoscalar charmed mesons  production, respectively. 
Although the discrepancy between the two FF determinations becomes somewhat smaller at larger transverse momenta, it remains significant throughout the investigated kinematic range. According to the results obtained, among the three charmed-meson species considered, the largest relative differences with respect to the KKKS08 predictions are observed for $ D^++D^-$ production. Note that more pronounced suppressions of the SMSKT19 predictions relative to KKKS08 were also observed for $ D^++D^-$ production through SIA in Fig.~\ref{fig:Dplus_SIA} than for \(D^0+\bar D^0\) production in Fig.~\ref{fig:D0_SIA} in the large-$x $ region.
Nevertheless, a direct correspondence between the SIA and hadroproduction ratios cannot be established, since the two processes probe different combinations of the individual partonic FFs. Moreover, the transverse-momentum distributions in hadroproduction involve integrations over the fragmentation variable $ z $. This is exactly the reason for observing alternating regions of enhancement and suppression as a function of $ x $ in SIA figures, while the hadroproduction ratios show a considerably smoother dependence on $ p_T $. 

Overall, the results presented in Fig.~\ref{fig:FCC100_all_mesons} show that the choice of charmed-meson FFs can lead to significant differences in the theoretical predictions of the inclusive production cross sections at FCC-hh. The discrepancies between different FF sets reach approximately $ 20- 40\%$  in several regions of the investigated transverse-momentum range and persist even at large transverse momenta, where the zero-mass approximation is expected to become increasingly reliable. Furthermore, the sensitivity to a particular range of $ z $, as well as to individual fragmentation channels, depends on the meson species and the kinematic conditions under consideration. These observations highlight the potential of future precise measurements of inclusive charmed-meson production at FCC-hh to provide complementary constraints on heavy-quark and gluon fragmentation.

\subsection{PDF dependence and associated uncertainties}

Having established the impact of the choice of FFs, we next examine the residual dependence on the PDFs. At multi-TeV energies and central rapidity, production in the interval $20 \leq p_T \leq 500\text{ GeV}$ probes small-to-moderate momentum fractions $x$ in the incoming protons, where gluon and heavy-quark ($c$, $b$) densities play a central role in initiating the hard scattering. Although considerable progress has been made in constraining the quark and gluon PDFs through global analyses of a wide variety of experimental measurements~\cite{NNPDF:2021njg,H1:2015ubc,Hou:2019qau,Bailey:2020ooq,ATLAS:2021qnl}, there are still some differences among modern PDF determinations which may originate from several sources, including the choice of experimental datasets, the PDF parametrization, the theoretical assumptions adopted in the analyses, and the methodologies used to determine and propagate PDF uncertainties. Therefore, in order to evaluate the potential of future FCC-hh measurements to provide additional constraints on charmed-meson FFs, it is also inevitable to investigate the sensitivity of the corresponding theoretical predictions to the PDFs of the incoming protons.

To investigate this sensitivity, we compare NLO predictions obtained with three modern global PDF sets, namely NNPDF4.0~\cite{NNPDF:2021njg}, CT18~\cite{Hou:2019efy} and MSHT20~\cite{Bailey:2020ooq}. All results are obtained with the KKKS08 ZM global fit FFs held fixed in order to disentangle the impact of the PDFs from that of the FFs discussed in the previous subsection. The calculations are performed again at $ \sqrt{s}=100 $ TeV and $ y=0 $ over the same transverse-momentum range, $ 20\leq p_T\leq500 $ GeV, with the central scale choice $ \mu_R=\mu_F=\mu_{FF}=p_T$.
In the following, we distinguish between the differences arising from the choice of the central PDF determination, which provide an indication of the sensitivity of the theoretical predictions to the differences among independent PDF sets, and the uncertainties propagated from these PDF analyses.

\begin{figure}[!tb]
    \centering
\includegraphics[scale=0.95]{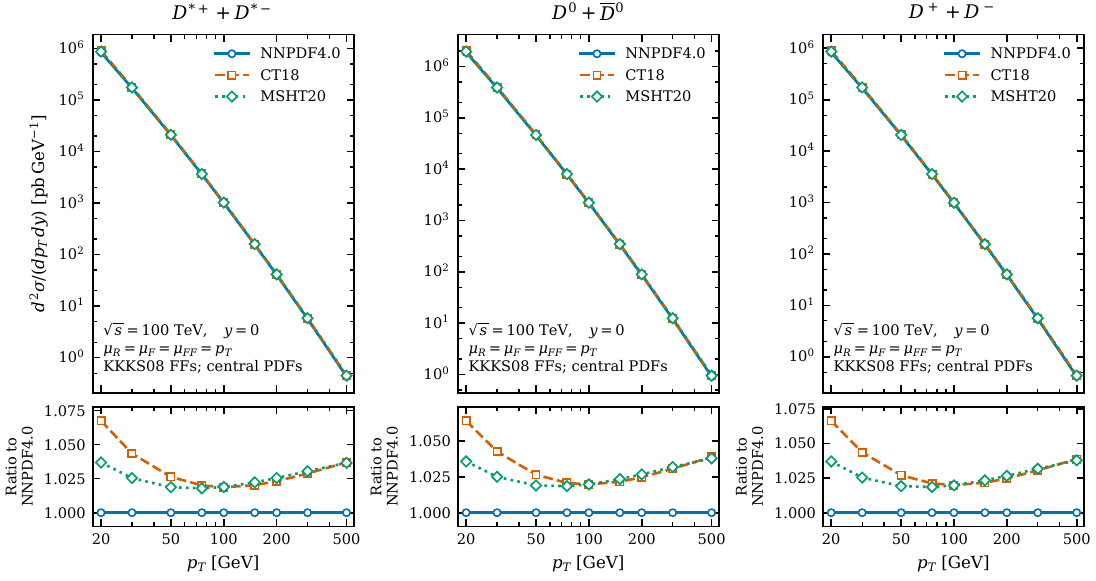}   
\caption{NLO double-differential cross sections $d^2\sigma/(dp_T\,dy)$ (upper panels) and ratios to NNPDF4.0 (lower panels) for $D^{*+} + D^{*-}$ (left), $D^0 + \bar{D}^0$ (middle), and $D^+ + D^-$ (right) production in $pp$ collisions at $\sqrt{s} = 100\text{ TeV}$ and $y = 0$, evaluated with central PDFs (NNPDF4.0, CT18, MSHT20), KKKS08 ZM global FFs, and $\mu_R = \mu_F =\mu_{FF}= p_T$. }
\label{fig:FCC100_PDF_all_mesons}
\end{figure}

Figure~\ref{fig:FCC100_PDF_all_mesons} displays the absolute $p_T$ spectra (upper panels) together with the ratios to the NNPDF4.0 prediction (lower panels) for all three charmed meson species across all three PDF sets. Note that only the central predictions of the individual PDF sets are considered in this figure. As can be seen from the upper panels, the three PDF sets are virtually indistinguishable on a logarithmic scale over the entire investigated transverse-momentum range. However, the corresponding ratios presented in the lower panels reveal some differences in both the magnitude and transverse-momentum dependence of the predictions. Overall, both CT18 and MSHT20 systematically yield slightly larger cross sections than NNPDF4.0 and are in a very good consistency at intermediate to large transverse momenta. The pattern is essentially the same for $D^{*\pm}$, $D^0+\bar D^0$ and $D^\pm$ production which indicate that the residual PDF dependence is driven by the common partonic luminosity rather than by meson-specific fragmentation. The largest differences among the central PDF predictions are observed at the lower end of the transverse-momentum range. For instance, for $ D^{*\pm} $ production at $ p_T=20 $ GeV, the predictions obtained using CT18 and MSHT20 are approximately $ 7\% $ and $ 4\% $ larger than the corresponding NNPDF4.0 prediction, respectively. Their differences are smallest at intermediate transverse momenta and become somewhat more pronounced towards the end of the investigated $p_T$ range.

Considering Figs.~\ref{fig:FCC100_all_mesons} and~\ref{fig:FCC100_PDF_all_mesons} together, one finds that three observables probe broadly similar combinations of the incoming parton distributions in the kinematic region considered, despite the differences in their final-state fragmentation dynamics. Note that while the differences between the central PDF predictions in Fig.~\ref{fig:FCC100_PDF_all_mesons} do not exceed approximately $ 7\% $ in the investigated kinematic range, the corresponding differences among the FF determinations in Fig.~\ref{fig:FCC100_all_mesons} reach approximately $ 20-40\%$ in several regions of transverse momentum, depending on the charmed-meson species.
Therefore, the change of the PDF set affects the three charmed-meson production cross sections in a largely correlated manner. This feature may also be relevant for future phenomenological studies in which the ratios of cross sections for different charmed-meson species are considered because part of the PDF dependence could cancel while sensitivity to the corresponding FFs is retained.
It is also worth noting that the somewhat larger differences among the predictions of these PDF sets at relatively small $p_T$ can be attributed to the larger differences between them at smaller momentum fractions of the incoming partons probed in this region. Actually, at $ \sqrt{s}=100 $ TeV, the production of charmed mesons at small $p_T$ can probe momentum fractions of the order of $ 10^{-3} $ or smaller, where different PDF sets have usually largest discrepancies, especially in the case of gluon PDF. This can be understood better considering the importance of gluon-induced subprocesses in high-energy hadroproduction.

\begin{figure}[!tb]
    \centering
\includegraphics[scale=0.95]{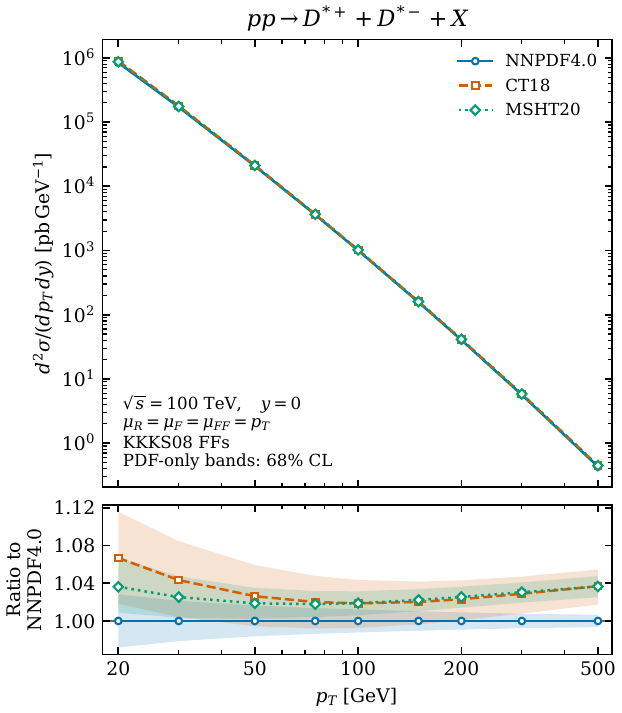}   
\caption{NLO double-differential cross section $d^2\sigma/(dp_T\,dy)$ (upper panel) and ratio to the central NNPDF4.0 prediction (lower panel) for $pp \to D^{*+} + D^{*-} + X$ at $\sqrt{s} = 100\text{ TeV}$ and $y = 0$, showing $68\%$ CL PDF-only uncertainty bands for NNPDF4.0, CT18, and MSHT20 with KKKS08 ZM global FFs and $\mu_R = \mu_F=\mu_{FF} = p_T$.}
\label{fig:FCC100_Dstar_PDF_bands}
\end{figure}

To quantify the uncertainties associated with the individual PDF determinations, we additionally propagate the PDF uncertainties of NNPDF4.0, CT18, and MSHT20 into the NLO predicted $D^{*+} + D^{*-}$ production as a representative case considering the fact that the remarkably similar PDF dependence observed for all three meson species in the preceding comparison.
The propagation of PDF uncertainties is performed using the uncertainty ensembles provided by the respective PDF analyses. Note that NNPDF4.0 analysis employs a Monte Carlo replica representation of PDF uncertainties, whereas the CT18 and MSHT20 analyses use the Hessian approach. Throughout this analysis, we take again KKKS08 FFs and keep the renormalization,  factorization, and fragmentation scales fixed at their central choice. Fig.~\ref{fig:FCC100_Dstar_PDF_bands} displays the $68\%$ confidence-level (CL) PDF-only uncertainty bands for $pp \to D^{*+} + D^{*-} + X$ at $\sqrt{s} = 100\text{ TeV}$ and $y = 0$. The upper panel again shows the absolute spectra, which remain overlapping within the line thickness. The lower panel shows the corresponding central predictions and uncertainty bands normalized to the central NNPDF4.0 prediction.

As can be seen, the magnitude of the propagated PDF uncertainties depends on both the PDF determination and the transverse momentum of the observed charmed meson. The differences among the central predictions are largest at $ p_T=20 $ GeV. The CT18 predictions are characterized by a relatively wider uncertainty band across the entire $20$--$500\text{ GeV}$ range compared with those obtained using NNPDF4.0 and MSHT20. However, its uncertainty band becomes narrower with increasing $p_T$ and the differences among the widths of the uncertainty bands of three PDF sets become less pronounced. The NNPDF4.0 predictions exhibit relatively small PDF uncertainties, at the level of $\pm1$--$2\%$, across most of the $p_T$ range. The MSHT20 band lies between the other two and exhibits a moderate dependence on $ p_T $. Another interesting observation is that, in some regions of transverse momentum, the differences among the central predictions are comparable to or larger than the individual PDF uncertainties. This observation emphasizes that a relatively small PDF uncertainty obtained using an individual PDF set does not necessarily mean that the dependence of the theoretical predictions on the choice of PDF determination is equally small. 

Moreover, the relatively weak dependence of the theoretical predictions on the choice of modern PDFs, together with their comparatively small associated uncertainties, is  encouraging from the perspective of future charmed-meson production measurements at the FCC-hh. Indeed, it suggests that the differences among the predicted cross sections arising from the choice of FFs are unlikely to be obscured by PDF uncertainties alone. Consequently, precise measurements of inclusive charmed-meson production at the FCC-hh could provide valuable information on charmed-meson FFs, particularly in combination with the main constraints provided by SIA measurements at the FCC-ee. In the following subsection, we investigate the dependence of the theoretical predictions on the renormalization, factorization, and fragmentation scales as the residual perturbative uncertainties associated with the truncation of the QCD expansion at NLO.

\subsection{Perturbative scale uncertainties}

In addition to the dependence of the theoretical predictions on the choice of PDFs and FFs as well as the PDF uncertainties  investigated in the previous subsections, the residual dependence on the unphysical renormalization ($\mu_R$), initial-state factorization ($\mu_F$), and fragmentation ($\mu_FF$) scales must be quantified as the potential impact of missing higher-order perturbative corrections.  
To this aim, we again focus on inclusive $D^{*+}+D^{*-}$ production at $\sqrt{s}=100$ TeV and $y=0$, employing the NNPDF4.0 NLO set together with the KKKS08 ZM global fit FFs. Following the standard three-scale prescription around the central scale $\mu_0 = p_T$, we independently vary the three scales over $\{p_T/2, p_T, 2p_T\}$. We also impose the additional constraint $\max(\mu_i,\mu_j)/\min(\mu_i,\mu_j) \leq 2$ for all pairs $(i,j) \in \{R, F, FF\}$ (excluding the two extreme corners where one scale is $2p_T$ while another is $p_T/2$), in order to avoid configurations involving large logarithms arising from substantially different scale choices. This prescription reduces the original 27 possible scale configurations to 15, including the central scale choice $ \mu_R=\mu_F=\mu_{FF}=p_T\).
Then, we calculate the perturbative scale uncertainty from the envelope of the predictions obtained using these 15 configurations at each value of $ p_T $.
The fractional upward and downward scale variations are calculated using the central NNPDF4.0 PDF member and applied onto the central replica-mean prediction. In addition to the individual PDF and scale uncertainty bands, we also present their combination in quadrature.

\begin{figure}[!tb]
    \centering
\includegraphics[scale=0.95]{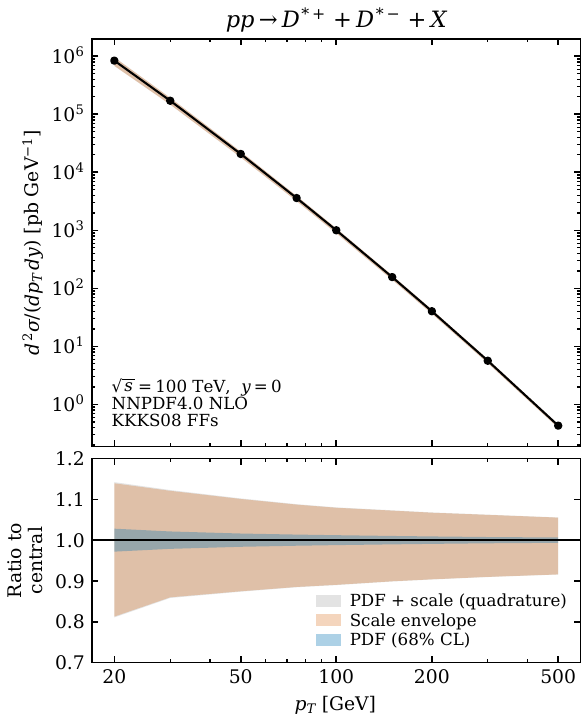}   
\caption{NLO double-differential cross section $d^2\sigma/(dp_T\,dy)$ (upper panel) and ratio to the central prediction (lower panel) for inclusive $D^{*+} + D^{*-}$ production at $\sqrt{s} = 100\text{ TeV}$ and $y = 0$ with NNPDF4.0 NLO and KKKS08 ZM global FFs, comparing the $68\%$ CL PDF uncertainty, the $15$-point scale variation envelope, and their quadrature combination.}
\label{fig:FCC100_Dstar_PDF_scale}
\end{figure}

Figure~\ref{fig:FCC100_Dstar_PDF_scale} shows the results obtained where the upper panel presents again the absolute differential cross section and the lower panel displays the corresponding uncertainty bands normalized to the central prediction. The three uncertainty bands include the PDF uncertainty at $68\%$ CL, the pure $15$-point perturbative scale envelope and their quadrature combination. As can be seen from the lower panel,  across the entire $20 \leq p_T \leq 500\text{ GeV}$ range, the residual perturbative scale uncertainty dominates the propagated PDF uncertainty. To be more precise, while the PDF uncertainty remains at the level of $\pm1$--$3\%$, the $15$-point scale envelope spans roughly $\pm 8\text{--}15 \%$ across the spectrum. Consequently, the combined PDF+scale band is governed almost entirely by the scale variation band. Note that the scale uncertainty band exhibits a noticeable asymmetry with respect to the central prediction, with the downward variations being larger in magnitude than the upward ones. For instance, at $ p_T=20 $ GeV, the scale variations lead to an upward uncertainty of approximately $ 14\% $ and a downward uncertainty of about $ 16\% $. With increasing transverse momentum, the scale uncertainty band becomes progressively narrower and reduce to about $ +6\% $ and $ -9\% $.
This reduction is consistent with the decreasing magnitude of the strong coupling constant at larger hard scales and the expected improvement of the convergence of the perturbative QCD expansion. Nevertheless, the residual scale uncertainty remains non-negligible even at $ p_T=500 $ GeV which highlights the potential importance of including higher-order perturbative corrections in future precision phenomenological studies of charmed-meson production at the FCC-hh.

It is interesting now to compare the magnitude of the scale uncertainties with the differences observed between the central predictions of different FF sets in the first subsection. While the scale uncertainties decrease from approximately $ 15\% $ at relatively small $ p_T $ to less than $ 10\% $ at large $ p_T $, the differences between the SKM18 and KKKS08 predictions for \(D^{*\pm}\) production remain at the level of approximately $ 25-30\% $. 
Moreover, the differences between the AKSRV17 and KKKS08 predictions increase with increasing $ p_T $ and reach approximately $ 20\% $ at $ p_T=500 $ GeV. Therefore, the differences associated with the choice of FFs can considerably exceed the scale uncertainty, especially in the large-$ p_T $ region. This observation suggests that future precise measurements of charmed-meson production at the FCC-hh could retain considerable sensitivity to the differences among existing FF determinations even in the presence of missing higher-order perturbative corrections.

\begin{figure}[!tb]
    \centering
\includegraphics[scale=0.85]{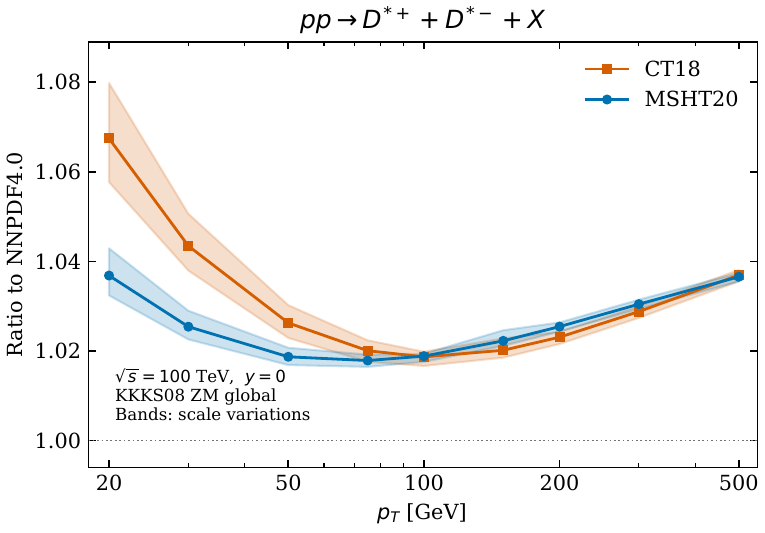}   
\caption{Ratios of NLO cross sections for inclusive $D^{*+} + D^{*-}$ production at $\sqrt{s} = 100\text{ TeV}$ and $y = 0$ using CT18 and MSHT20 relative to NNPDF4.0 (evaluated with central PDF member and KKKS08 ZM global FFs). The central curves correspond to $ \mu_R=\mu_F=\mu_{FF}=p_T\), while the shaded bands represent the pointwise envelopes of the ratios obtained from the 15-point scale variation prescription, with identical scale configurations used in the numerator and denominator of each ratio.}
\label{fig:FCC100_Dstar_PDF_ratio_scales}
\end{figure}

It is also important to investigate the stability of the differences between the central PDF predictions under perturbative scale variations. On one hand, the predictions obtained using CT18 and MSHT20 are systematically larger than those obtained using NNPDF4.0 as illustrated in Fig.~\ref{fig:FCC100_PDF_all_mesons}. On the other hand, the perturbative scale uncertainty in the absolute cross section is generally larger than these differences. Considering these two, one may ask to what extent the relative differences among the PDF predictions are affected by the choice of perturbative scales. To investigate this issue, we calculate the ratios of the central predictions obtained using CT18 and MSHT20 to those obtained using NNPDF4.0 for each of the 15 allowed scale configurations.
All predictions are obtained using PDF member 0 and the same KKKS08 NLO ZM global fit FFs. In each of the $15$ scale configurations, the scales $\mu_R$, $\mu_F$, and $\mu_FF$ are set to the same values in the numerator and denominator and the bands are the pointwise envelopes of the ratios over the same 15 scale configurations employed above. This prescription accounts for the correlated response of the cross sections to changes in the perturbative scales. Therefore, we can investigate the extent to which the scale dependence cancels in the ratios. Note that these bands do not include the PDF uncertainties associated with the individual PDF determinations.

Figure~\ref{fig:FCC100_Dstar_PDF_ratio_scales} shows the results obtained at $ \sqrt{s}=100 $ TeV and $ y=0 $. The central curves correspond to the scale choice $ \mu_R=\mu_F=\mu_{FF}=p_T$ . As can be seen, the residual perturbative scale dependence in the cross-section ratios is reduced to a large extent compared with that observed for the absolute cross section in Fig.~\ref{fig:FCC100_Dstar_PDF_scale}.
The largest residual scale dependence is observed for the CT18-to-NNPDF4.0 ratio at the lower end of the transverse-momentum range. Although the scale uncertainty in the absolute cross section is of the order of $ 15\% $ in this region, the residual scale uncertainty in the ratio is only of the order of $ 1\% $. The corresponding MSHT20-to-NNPDF4.0 ratio exhibits an even smaller residual scale dependence at relatively small transverse momenta. As $ p_T $ increases, the uncertainty bands associated with both ratios become considerably narrower. Moreover, the scale uncertainty bands remain above unity throughout whole $ p_T $ interval which indicates that the systematically larger CT18 and MSHT20 predictions compared with NNPDF4.0 constitute a stable feature of the present NLO predictions with respect to the investigated perturbative scale variations.  
The substantial cancellation of the scale dependence in these ratios can be understood considering the fact that the numerator and denominator share the same perturbative hard-scattering cross sections, FFs, and scale configurations. However, the cancellation is not exact because different PDF determinations exhibit different momentum-fraction and scale dependences.
These findings emphasize that the differences observed in the PDF comparison cannot be regarded merely as a consequence of the particular central scale choice adopted in the present calculations.

Overall, the results presented here demonstrate that the choice of charmed-meson FFs remains an important source of variation in the theoretical predictions, particularly at large transverse momenta, where both PDF and perturbative scale uncertainties become relatively smaller. Therefore, future improvements in the perturbative description of inclusive charmed-meson hadroproduction besides precise measurements at FCC-ee and FCC-hh, would be particularly valuable for disentangling the effects of initial-state parton distributions, perturbative QCD dynamics, and final-state fragmentation, and for improving the determination of universal charmed-meson FFs.

%

\section{Summary and conclusion}\label{sec:five}

In this paper, we have performed a comprehensive phenomenological study of inclusive open-charm meson production, specifically $D^{*+} + D^{*-}$, $D^0 + \bar{D}^0$, and $D^+ + D^-$, under the kinematic conditions of the proposed FCC, covering both the $e^+e^-$ (FCC-ee) and $pp$ (FCC-hh) collision programs within the collinear QCD factorization framework.
The main objective has been to determine the phenomenological consequences of the differences among the available charmed-meson FFs and to investigate the potential of future FCC measurements to improve our knowledge of heavy-flavor fragmentation dynamics. To this aim, we have employed the KKKS08 (NLO GM and ZM global fits), AKSRV17 (NLO), SKM18 (NLO and NNLO), and SMSKT19 (NLO and NNLO) FF sets, where available for the corresponding meson species.  They were reconstructed from their published parametrisations, evolved with the time-like DGLAP equations, and used to generate predictions for absolute SIA spectra and for double-differential hadroproduction cross sections.
By performing a detailed comparison of these FF sets at several fragmentation scales relevant to the FCC-ee operating energies, we showed that there are considerable differences between them in both the magnitude and the momentum-fraction dependence of the charm, bottom, and gluon FFs.
In particular, the gluon FFs exhibited pronounced differences in shape due to the different parametrization assumptions and the limited direct experimental constraints on gluon fragmentation into charmed mesons. The differences among the various FF determinations remain considerable even at large fragmentation scales. However, the differences between NLO and NNLO central FFs are minor at all scales.

For the FCC-ee study, the ratios of the absolute SIA spectra to the KKKS08 NLO reference calculated at four center-of-mass energies, $\sqrt{s}=91.2$, 160, 240 and 365 GeV, including photon exchange, $ Z $-boson exchange, and their interference, reveal sizable, strongly $x$-dependent discrepancies across FF sets. Actually, the differences reach $\sim 20\text{--}40\%$ over much of the spectrum and exceeding $50\%$ near the kinematic boundaries and cannot generally be represented by a simple overall normalization factor.
These patterns persist from the $Z$ pole to the $t\bar t$ threshold, while the differences between the NLO and NNLO variants of a given set remain modest.  These findings highlight the importance of future high-precision, multi-energy measurements at FCC-ee to put complementary constraints on both the input parametrisations and their scale evolution.

For the FCC-hh study, we calculated the inclusive double-differential cross sections at NLO within the zero-mass approximation at a center-of-mass energy of $ \sqrt{s}=100 $ TeV, central rapidity $ y=0 $, and transverse momenta in the range $ 20\leq p_T\leq500 $ GeV using the same FF sets.
Our FCC-hh results revealed a substantial dependence of the predicted cross sections on the choice of charmed-meson FFs. For all three meson species, the KKKS08 predictions were found to be systematically larger than those obtained using the other FF determinations over whole $ p_T $ range. In the case of \(D^{*\pm}\) production, the difference between the AKSRV17 and KKKS08 predictions increased with increasing $ p_T $, reaching approximately $ 20\% $ at $p_T=500 $ GeV, whereas the SKM18 predictions remained approximately $ 25 - 30\%$  smaller than the KKKS08 results. For $D^0+\bar D^0$ and $D^\pm$ production, the SMSKT19 predictions exhibited sizeable suppressions relative to KKKS08, with the largest discrepancies at the level of $ 40\% $ observed for charged pseudoscalar charmed mesons.
The persistence of these differences even at large transverse momenta demonstrates the considerable sensitivity of inclusive charmed-meson hadroproduction at FCC-hh to the choice of FF determination.

To specify the relative importance of other sources of theoretical uncertainty, we also investigated the dependence of the hadroproduction predictions at FCC-hh on the PDFs and on the choice of renormalization, factorization, and fragmentation scales in the case of $ D^{*\pm} $ production. To this aim, we employed three modern PDF determinations, namely NNPDF4.0, CT18, and MSHT20. As a consequence, we found  a remarkably similar relative PDF dependence for all three charmed-meson species.
The differences among the central PDF predictions did not exceed approximately $ 7\% $ over the investigated transverse-momentum range and were considerably smaller than those arising from the choice of FFs. Moreover, we found that the propagated PDF uncertainties are at the level of a few percent or less. We also investigated the residual perturbative scale dependence, based on a 15-point variation of the three scales, and found that the scale uncertainty is significantly larger than PDF uncertainties.
The magnitude of the scale uncertainty decreases with increasing transverse momentum, from approximately $ 15\% $ at the lower end of the investigated range to less than $ 10\% $ at its upper end. Consequently, particularly at large $ p_T $, the differences between the central FF predictions can considerably exceed the estimated scale uncertainty. An additional interesting observation was the significant cancellation of the scale uncertainty in cross-section ratios between PDF sets evaluated with matched scales, resulting in uncertainties generally at the sub-percent level at intermediate and large transverse momenta.

Taken together, the results of the present study indicate that the present theoretical uncertainty on open-charm production at future collider energies is still dominated by the choice of charmed-meson FFs which can lead to differences of several tens of percent in the predicted cross sections. However, due to the absence of a consistent set of FF uncertainty ensembles for all the determinations considered, the spread among the central FF predictions does not constitute a statistically defined uncertainty. The residual perturbative scale uncertainties are generally smaller, and the dependence on modern PDF determinations and their associated uncertainties is considerably less pronounced. 
These findings confirms that the high-precision, high-luminosity measurements across the multi-stage FCC-ee program and wide-$p_T$ FCC-hh runs can be considered as a powerful framework to improve the determination of the relevant FFs. Moreover, flavour-tagged measurements, a separate determination of prompt and bottom-decay contributions, and measurements of charmed mesons inside jets could provide further information for disentangling the individual partonic fragmentation channels.
Finally, our findings provide strong motivation for future comprehensive global analyses of charmed-meson FFs including the complementary pseudo experimental data from FCC-ee and FCC-hh together with consistent higher-order QCD calculations and reliable uncertainty quantification. Such a comprehensive analysis will be the focus of our forthcoming work.

%
\section*{ACKNOWLEDGEMENTS}
M.~Goharipour would like to acknowledge the Scientific and Technological Research Council of Türkiye (TÜBİTAK) for financial support under the 2221 - Fellowships for Visiting Scientists and Scientists on Sabbatical Leave Program.

%

\bibliographystyle{apsrev4-1}
\bibliography{article}

\end{document}